\documentclass[preprint]{ptephy_v2}

\preprintnumber{XXXX-XXXX} 
\usepackage{hyperref}

\usepackage{amsmath}
\usepackage{mhchem}
\usepackage{hyperref}
\usepackage{graphics}
\usepackage{subfig}
\usepackage{url}
\usepackage[separate-uncertainty=true]{siunitx}
\usepackage{makecell}
\usepackage{comment}

\newcommand{\Mu}{\mathrm{Mu}}
\newcommand{\aMu}{\overline{\mathrm{Mu}}}
\newcommand{\dd}{\mathrm{d}}
\newcommand{\tauMu}{\tau_{\mu}}
\newcommand{\Pconv}{P_{\Mu\to\aMu}^{\mathrm{int}}}

\newcommand{\refcite}[1]{Ref.~\cite{#1}}
\newcommand{\refscite}[1]{Refs.~\cite{#1}}
\newcommand{\reffig}[1]{Fig.~\ref{#1}}
\newcommand{\reffiginit}[1]{Figure~\ref{#1}}

\newcommand{\reftab}[1]{Table~\ref{#1}}
\newcommand{\refeqn}[1]{Eq.~(\ref{#1})}

\newcommand{\refsec}[1]{Sec.~\ref{#1}}
\newcommand{\refapp}[1]{Appendix~\ref{#1}}

\DeclareSIUnit\muplus{\mbox{$\mu^+$}}
\DeclareSIUnit\cnt{counts}
\DeclareSIUnit\evt{events}
\DeclareSIUnit\mmmrad{mm~mrad}
\usepackage{lineno}

\begin{document}

\title{Accelerator-assisted search for muonium-to-antimuonium conversion using laser ionization}


\author[1]{Shusei Kamioka}
\affil{High Energy Accelerator Research Organization (KEK), Tokai, Ibaraki 319-1106, Japan}

\author[1]{Naritoshi Kawamura}

\author[2]{Masato Kimura\thanks{masato.kimura@phys.s.u-tokyo.ac.jp}}
\affil{Graduate School of Science, University of Tokyo, Bunkyo, Tokyo 113-0033, Japan}

\author[1]{Masashi Otani}





\begin{abstract}%
Muonium-to-antimuonium conversion provides a promising approach to search for physics beyond the Standard Model that violates individual lepton-flavor numbers by two units. 
We propose a new approach using laser ionization of antimuonium and muon acceleration. 
A muon accelerator, an emerging technology for next-generation muon experiments, is employed for signal identification and background rejection. 
In this work, we formulate the experimental method and quantitatively assess its sensitivity.
As a realistic benchmark, we show the sensitivity at the J-PARC muon accelerator. 
A single-event sensitivity of \num{1e-11} is expected after \qty{300}{days} of beam exposure, corresponding to about an order of magnitude below the current best limit for a ${(V-A)\times(V-A)}$ interaction.
In contrast to the conventional scheme, the proposed method allows the magnetic field in the conversion region to be chosen independently of the detection system, which provides complementary information on the conversion process.
\end{abstract}

\subjectindex{C31, H1}

\maketitle


\section{Introduction\label{sec:intro}}

Muonium, $\Mu = (\mu^+e^-)$, is a hydrogen-like bound state of a positive muon and an electron.
Owing to its purely leptonic nature, it is free of hadronic structure and is described with high precision by quantum electrodynamics~(QED).
It has therefore long served as a clean system for probing fundamental symmetries and physics beyond the Standard Model in the electron-muon sector~\cite{10.1007/BFb0104314,Jungmann2004Muonium}.

Among such searches, the spontaneous conversion of muonium into antimuonium, $\aMu=(\mu^-e^+)$, occupies a unique position~\cite{Pontecorvo:1957cp,PhysRev.123.1439}.
The process changes the muon and electron lepton-flavor numbers by two each, $\Delta L_\mu=-\Delta L_e = 2$, while conserving total lepton number;
it is therefore forbidden by an additive lepton-flavor conservation law, and its rate is unobservably small in the Standard Model.
Conversely, a sizable amplitude arises in a variety of extensions beyond the Standard Model~(BSM).
The relevant interactions are not directly constrained by the stringent experimental limits on the $\Delta L_\mu=1$ processes $\mu^+\to e^+\gamma$, $\mu^+\to e^+e^+e^-$, and $\mu^-$--$e^-$ conversion in nuclei, which makes $\Mu$-to-$\aMu$ conversion a complementary probe of charged-lepton flavor violation~\cite{bg4z-dmgb}.

The most stringent limit to date was set by MACS at PSI~\cite{Willmann:1998gd}.
There, the conversion process was searched for in vacuum through the time-coincident detection of the Michel electron from the decay of $\mu^-$ in $\aMu$ and the shell positron left behind.
The former would be detected by a magnetic spectrometer surrounding the conversion region while the latter would be electrostatically accelerated to \qty{7}{\kilo\electronvolt} and transported to a separate detector.
They yielded an upper limit on the conversion probability of $\Pconv(B=\qty{0.1}{\tesla}) \le 8.3\times10^{-11}$ at 90\% confidence level (CL).
They argued that the sensitivity was limited by backgrounds from ordinary $\Mu$ decays that share the signal topology. 
That is, accidental coincidences involving Bhabha scattering of the decay positron in the surrounding material and the rare decay $\mu^+ \to e^+e^+e^-\nu_e\bar{\nu}_\mu$.
While these are reducible in principle, \refcite{Ghosh:2025dsj} identified an independent and intrinsic background source, albeit at a level far below the reach of present experiments.

A next-generation experiment, MACE~\cite{Bai:2024skk}, is currently under development in China, aiming to improve the sensitivity by two to three orders of magnitude.
It represents a substantial advance in beam intensity and detector performance while building on the same coincidence technique.

In the coincidence technique, either MACS or MACE, the conversion region lies inside the magnetic spectrometer, so that its field is tied to the detection principle.
Both of them operate at \qty{0.1}{\tesla}, a value chosen as a balance between the spectrometer performance and the suppression of the conversion by the magnetic field.
Since the conversion probability and its magnetic-field dependence depend on the BSM models~\cite{PhysRevD.53.560,HOU1995145}, measurements under different fields provide complementary information.
In addition, an experimental approach with different background characteristics would provide an independent test of the conversion signal.

In this paper, we propose a new experimental scheme for the $\Mu$-to-$\aMu$ conversion search that combines laser ionization with muon acceleration, and we formulate its signal yield. 
The scheme builds on the previous proposal based on laser ionization of the converted $\aMu$~\cite{Kawamura:2021lqk, Kawamura:doi:10.7566/JPSCP.45.011088}, in which the low-energy $\mu^-$ was transported by electrostatic acceleration, requiring a microchannel plate (MCP) for detection. 
We instead accelerate the $\mu^-$ with radio-frequency~(RF) fields, a technique now emerging as practical~\cite{PhysRevLett.134.245001}, to benefit signal identification and background suppression.
Specifically, the scheme provides
(i)~signal identification that combines charge and mass selection by the accelerator acceptance with muonic X-ray tagging,
(ii)~background suppression through a narrow, controllable time gate defined by the laser ionization timing and the accelerating radio frequency, a small, well-defined beam spot at the detector, and a long flight path that places the detector well away from the $\Mu$ production target and upstream beamline, and
(iii)~a wider choice of detectors, including scintillators, and of the stopping material that serves as the source of characteristic muonic X-rays, enabled by a final $\mu^-$ kinetic energy high enough for detection with good energy and time resolution.
As in the original proposal, the scheme avoids coincidence detection of muon decay products.
In addition, the magnetic field in the conversion region can be chosen independently of the detection principle, within the limits imposed by $\mu^-$ extraction and transport.
The signal-yield formulation itself is independent of the acceleration and offers insight into the experimental design.

The paper is organized as follows.
\refsec{sec:physics} summarizes the physics motivation and the dependence of the conversion probability on the interaction type and on the magnetic field.
\refsec{sec:setup} describes the experimental concept, the background rejection principle, and a facility-independent expression for the sensitivity.
\refsec{sec:ses} presents the sensitivity estimate for the H2 area at the J-PARC Materials and Life Science Experimental Facility~(MLF).
\refsec{sec:discuss} gives a discussion and outlook.

\section{Conversion probability and its field dependence\label{sec:physics}}

Numerous theoretical frameworks predict conversion probabilities above the Standard Model expectation, as comprehensively reviewed, e.g., in \refscite{PhysRevD.102.095001,PhysRevD.105.015026}.
Any new physics scenario involving the process can be expressed by an effective Lagrangian at the energy scale $\Lambda$,
\begin{equation}
    \mathcal{L}_\mathrm{eff}
    =
    -\frac{1}{\Lambda^2} \sum_i c_iQ_i,
\end{equation}
where $c_i$'s are the short distance Wilson coefficients of the effective operators $Q_i$'s.
The lowest possible operators must be of dimension six.
The conversion proceeds coherently, and its probability is proportional to $c_i^2\Lambda^{-4}$.
For example, the operator corresponding to a ${(V-A)\times(V-A)}$ interaction is
\begin{equation}
    Q_1 = (\bar{\mu}\gamma_\lambda(1-\gamma_5)e)(\bar{\mu}\gamma^\lambda(1-\gamma_5)e).
\end{equation}
For $c_1=1$, the current experimental limit translates into the lower bound $\Lambda \gtrsim \qty{5.4}{\tera\electronvolt}$~\cite{PhysRevD.102.095001}.

In the weak-mixing and short-time limit the conversion probability can be expressed as a function of the elapsed time after the onset of the conversion $t$,
\begin{equation}
    \label{eq:P_t}
    P_{\Mu\to\aMu}(t) = C t^2,
\end{equation}
where $C$ is determined by the off-diagonal $\Mu\text{\textendash}\aMu$ mixing matrix element.
The conversion is strongly suppressed in matter because $\Mu$ and $\aMu$ interact differently in the surrounding material, so that the conversion inside the $\Mu$ target is neglected and each atom is assumed to be in a pure $\Mu$ state upon emission into vacuum.
Therefore, in the present treatment, we define $t$ as the time elapsed since the emission.
According to \refeqn{eq:P_t}, $C$ is the parameter of interest to which the present search is directly sensitive. 
Historically, however, experimental results have usually been expressed in terms of the conversion probability integrated over the muon lifetime.
Denoting this quantity by $\Pconv$, the time-dependent conversion probability can be written as
\begin{equation}
    \label{eq:conversion_time}
    P_{\Mu\to\aMu}(t)
    =
    \frac{\Pconv}{2}
    \left(
        \frac{t}{\tau_\mu}
    \right)^2 .
\end{equation}
For comparison with previous searches, we express the sensitivity of the present experiment in terms of $\Pconv$ throughout this paper.

The transition matrix element depends on the $\Mu$ hyperfine state even in the zero-field limit, since the singlet and triplet states generally have different couplings to the new interaction~\cite{PhysRevD.53.560,HOU1995145}.
An external magnetic field further modifies the conversion probability.
For the states with $m_F=\pm1$, $\Mu$ and $\aMu$ experience Zeeman shifts in opposite directions, resulting in an energy mismatch between the corresponding states and hence a suppression of the conversion.
For the states with $m_F=0$, the triplet and singlet states mix in the presence of a magnetic field.
Since the sign of the Zeeman interaction is opposite for $\Mu$ and $\aMu$, the mixing coefficients of the corresponding eigenstates are different.

Consequently, the magnetic-field dependence of the conversion probability depends on the underlying interaction structure.
Following \refcite{Willmann:1998gd}, this dependence is expressed in terms of the magnetic-field correction factor $S_B(B)$ as
\begin{equation}
P_{\Mu\to\aMu}(t;B)=S_B(B)P_{\Mu\to\aMu}(t;B=0).
\end{equation}
Table~\ref{tab:magnetic_factor} summarizes representative values of $S_B(B)$ for different interaction types, taken from \refcite{Willmann:1998gd}.

In the present scheme, the magnetic field in the $\Mu$-to-$\aMu$ conversion region is not fixed by the detection principle, as described later.
It can therefore be treated as an additional experimental control parameter, allowing the relative sensitivity to different interaction structures to be varied~\cite{PhysRevD.108.095029}.

\begin{table}[t]
\centering
\caption{
Magnetic-field correction factors $S_B(B)$ for the $\Mu$-to-$\aMu$ conversion probability, taken from \refcite{Willmann:1998gd}.
}
\label{tab:magnetic_factor}
\begin{tabular}{lccc}
\hline
Interaction type & \qty{2.8}{\micro\tesla} & \qty{0.1}{\tesla} & \qty{100}{\tesla} \\
\hline
$SS$
& 0.75 & 0.50 & 0.50 \\
$PP$
& 1.0 & 0.90 & 0.50 \\
$(V\pm A)\times(V\pm A)$ or $(S\pm P)\times(S\pm P)$
& 0.75 & 0.35 & 0.0 \\
$(V\pm A)\times(V\mp A)$ or $(S\pm P)\times(S\mp P)$
& 0.95 & 0.78 & 0.67 \\
\hline
\end{tabular}
\end{table}

\section{Experimental concept\label{sec:setup}}

\subsection{Overview\label{sec:setup:overview}}

\begin{figure}[t]
    \centering
    \includegraphics[width=0.95\linewidth]{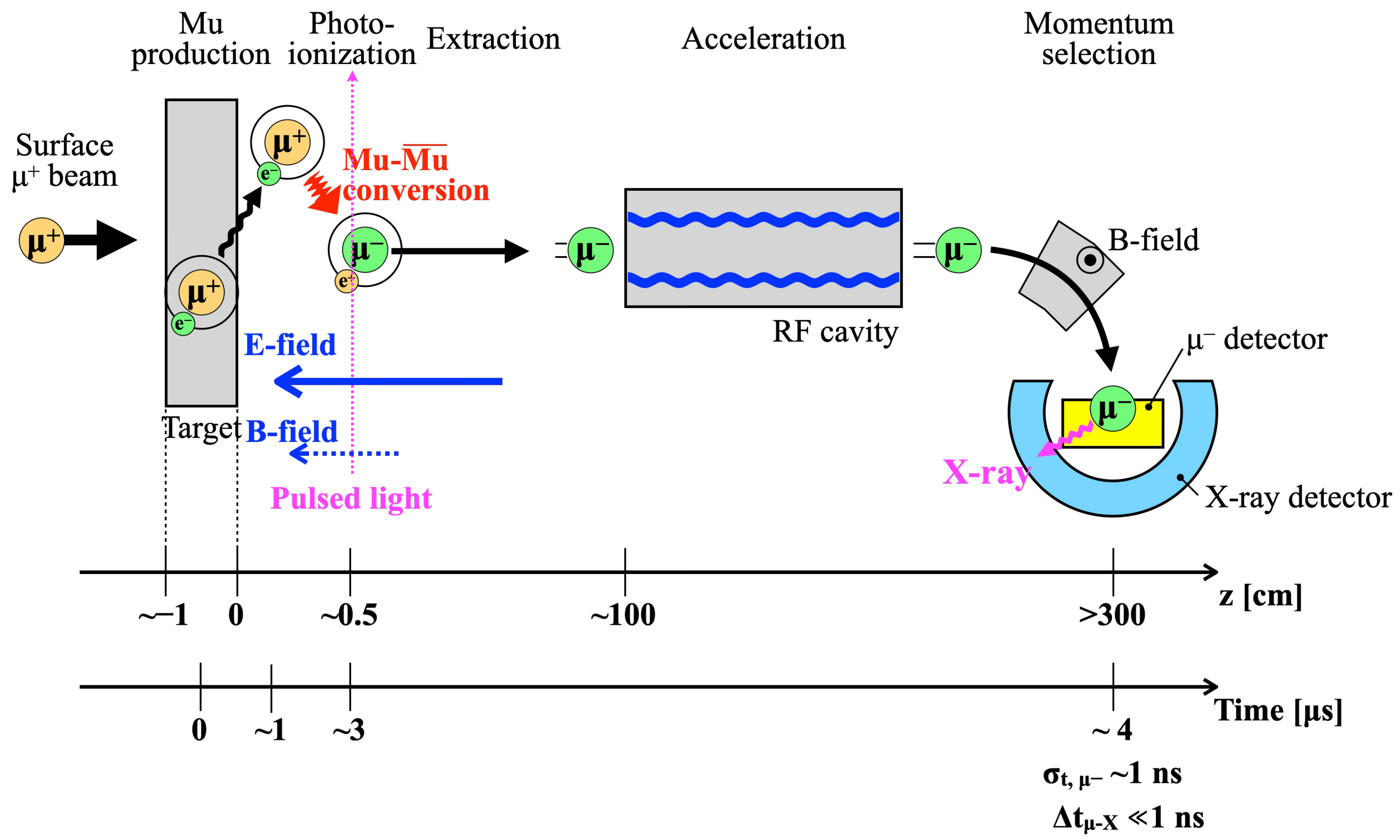}
    \caption{Conceptual schematic of the proposed scheme.
    $\Mu$ produced in a target by the surface muon beam diffuses out into vacuum and may convert to $\aMu$.
    Pulsed light ionizes the $\aMu$, and the resulting thermal $\mu^-$ is injected into an accelerator and transported to a detector.
    The $\mu^-$ stopped in the detector forms a muonic atom and emits characteristic X-rays, which are also tagged.
    Typical spatial and temporal scales are shown at the bottom.}
    \label{fig:setup}
\end{figure}

The proposed scheme consists of five stages: 
$\Mu$ production, free evolution in vacuum, laser ionization, acceleration of the resulting $\mu^-$, and its detection.
\reffiginit{fig:setup} illustrates the concept of this scheme.

A pulsed, quasi-monoenergetic surface muon beam is stopped in a target such as silica aerogel, from which thermal $\Mu$ diffuses out into the vacuum.
The emitted $\Mu$ drifts in the conversion region in front of the target, where the $\Mu$-to-$\aMu$ conversion proceeds without disturbance from collisions.
At a delay of $t_\mathrm{L}\sim\qty{3}{\micro\second}$ after the arrival of the surface muons, pulsed light irradiates the conversion region and ionizes $\Mu$ and, if present, $\aMu$ by resonant excitation followed by ionization with a second light pulse.
The magnetic field of the conversion region can be set arbitrarily within experimental limitations such as instrumental capability or charged particle extraction~\cite{10.1063/1.1145443}, as illustrated in \refsec{sec:ses:setup}.

An electrostatic field applied across the conversion region extracts the thermal $\mu^-$.
It is then injected into an RF linear accelerator to gain a kinetic energy $T_\mathrm{f}$, whereas in the original idea~\cite{Kawamura:2021lqk} it was transported directly to a MCP detector.
The accelerated $\mu^-$ beam is then momentum-selected by a bending magnet before being transported to the detector.
The higher kinetic energy broadens the range of an active stopping detector thanks to its longer stopping range, where its arrival time and energy are measured to identify the incoming $\mu^-$ signal.
In addition, the geometric emittance decreases with increasing beam energy, allowing a smaller beam spot size at the detector. 
This can reduce the required detector area and suppress background contributions associated with the detector volume.
After stopping in the detector material, the $\mu^-$ forms a muonic atom and emits characteristic muonic X-rays, which are tagged either by the same detector or by a separate, surrounding detector.

The signal is thus a $\mu^-$ that
(1)~carries a charge of $-e$,
(2)~has the muon mass $m_\mu$,
(3)~originates at the laser irradiation time $t_\mathrm{L}$, and 
(4)~produces muonic X-rays at the stopping point.
Each of these properties is used for background rejection, as described in \refsec{sec:setup:bg}.

\subsection{Signal yield\label{sec:setup:conv}}
Unlike the conventional coincidence scheme, the present scheme samples the $\aMu$ population only within the laser interaction region at the time of laser irradiation.
In addition, only the $\mu^-$ that are transmitted through the extraction and acceleration sections reach the detector.
Let $R_{\mu^{+}}$ denote the surface muon intensity and $\eta_{\Mu}$ the yield of Mu atoms emitted into vacuum per incident surface muon.
The rate of $\mu^-$ delivered to the detector can then be written as
\begin{equation}
  R_{\mu^-}^{\rm trans}
  =
  R_{\mu^{+}}\,
  \eta_{\Mu}\,
  \Pconv\,
  f_{\rm sample}\,
  P_{\rm ion}\,
  \epsilon_{\rm decay}\,
  \epsilon_{\rm trans},
  \label{eq:signal_yield}
\end{equation}
where $f_{\rm sample}$ accounts for the finite laser interaction region and the time dependence of the $\Mu$-to-$\aMu$ conversion, $P_{\rm ion}$ is the ionization probability within the interaction region, $\epsilon_{\rm decay}$ is the decay survival probability after ionization, and $\epsilon_{\rm trans}$ is the transport efficiency through the extraction and acceleration sections.
Note that $P_{\Mu\to\aMu}^{\rm int}f_{\rm sample}$ equivalently represents the fraction of emitted $\Mu$ atoms that are present as $\aMu$ within the laser interaction region at the instant of laser irradiation. 
The probability $\epsilon_{\rm decay}$ is naturally of $\mathcal{O}(1)$ and the efficiency $\epsilon_{\rm trans}$ can approach unity with appropriate beam optics.
Sufficient laser pulse energy realizes $P_{\rm ion}$ of $\mathcal{O}(1)$.
In contrast, $f_{\rm sample}$ must be evaluated from the spatial and temporal distribution of $\Mu$.

We evaluate $f_{\rm sample}$ using the model derived in
\refapp{sec:app:sigcalc}.
In this model, $\Mu$ emission from the production target and its subsequent ballistic propagation in vacuum are taken into account together with the time dependence of the $\Mu$-to-$\aMu$ conversion.
For the numerical example below, we assume a single instantaneous surface muon bunch, a uniform initial $\Mu$ distribution in the silica aerogel target, and a Maxwell--Boltzmann velocity distribution with cosine-law emission into vacuum.
We use a diffusion coefficient of $D=\qty{870}{\square\centi\meter\per\second}$ for laser-ablated silica aerogel and a temperature of \qty{320}{\kelvin}~\cite{ZHANG2022167443}.
Here, we define the $z$-axis along the beam axis and calculate $f_{\rm sample}$ for the region $z_1<z<z_2$.
The calculation is performed in one dimension, assuming that the ionization laser sufficiently covers the transverse extent of the $\Mu$ distribution.

\begin{figure}[t]
  \centering
  \includegraphics[width=0.49\linewidth]{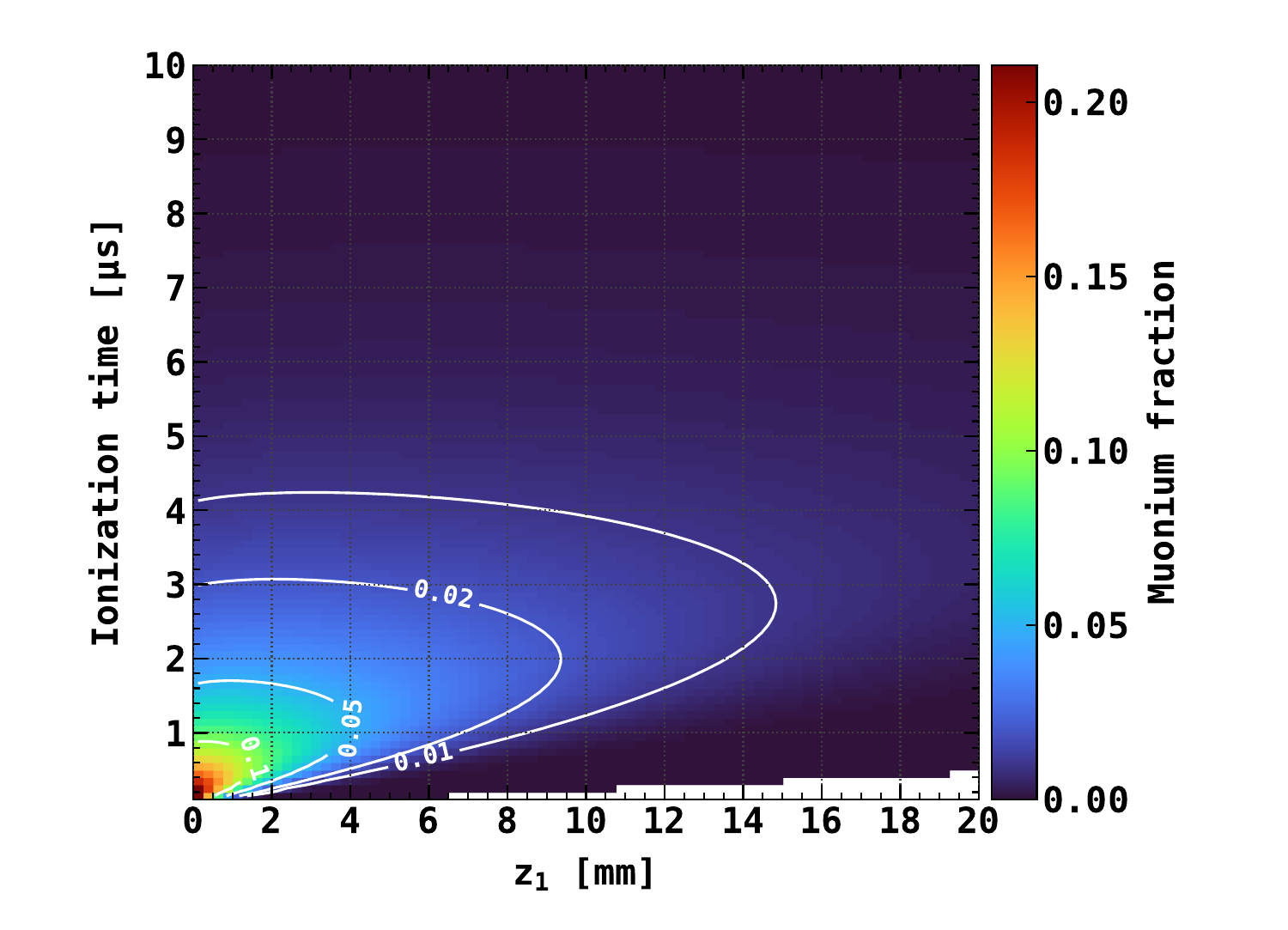}
  \hfill
  \includegraphics[width=0.49\linewidth]{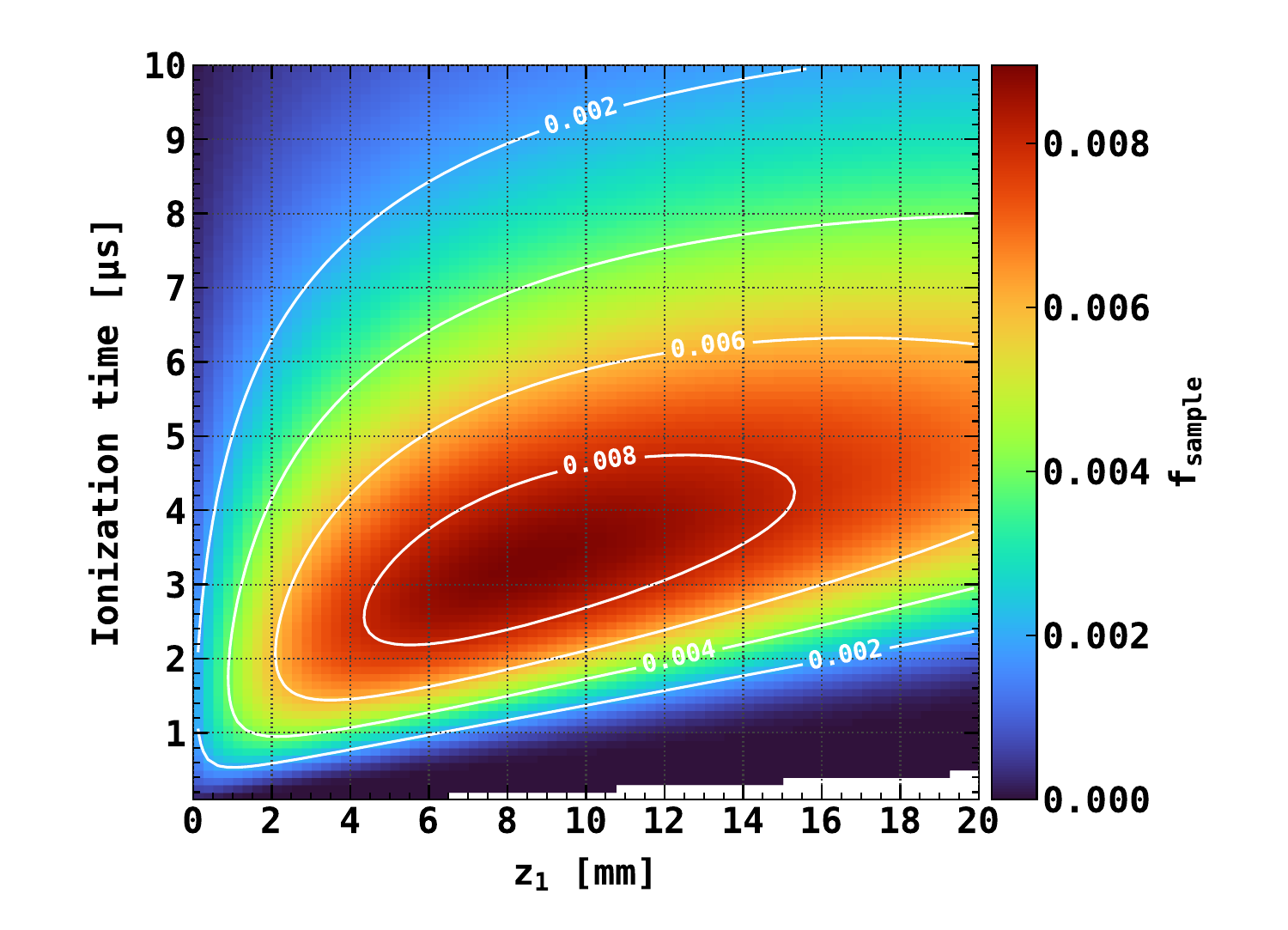}
  \caption{
      Fraction of $\Mu$ atoms within the laser-irradiation region~(left) and $f_{\rm sample}$~(right) as functions of the laser-irradiation time $t$ and the position $z_1$, with the irradiation region defined as
      $z_1<z<z_2=z_1+\qty{1}{\milli\meter}$.
      The origin $z=0$ corresponds to the surface of the $\Mu$ production target.
  }
  \label{fig:laser_eff}
\end{figure}

\begin{figure}[t]
  \centering
  \includegraphics[width=0.45\linewidth]{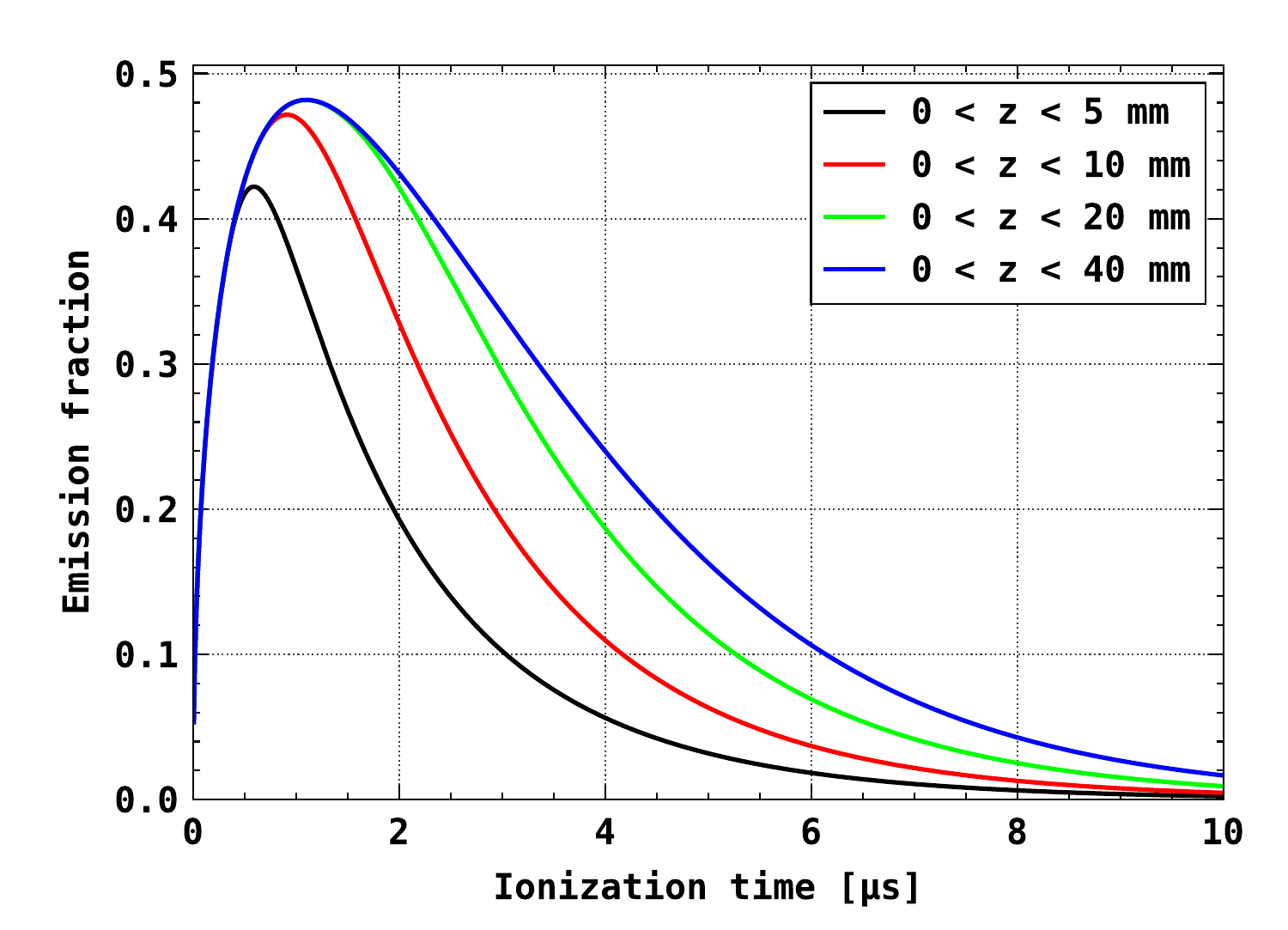}
  \hfill
  \includegraphics[width=0.45\linewidth]{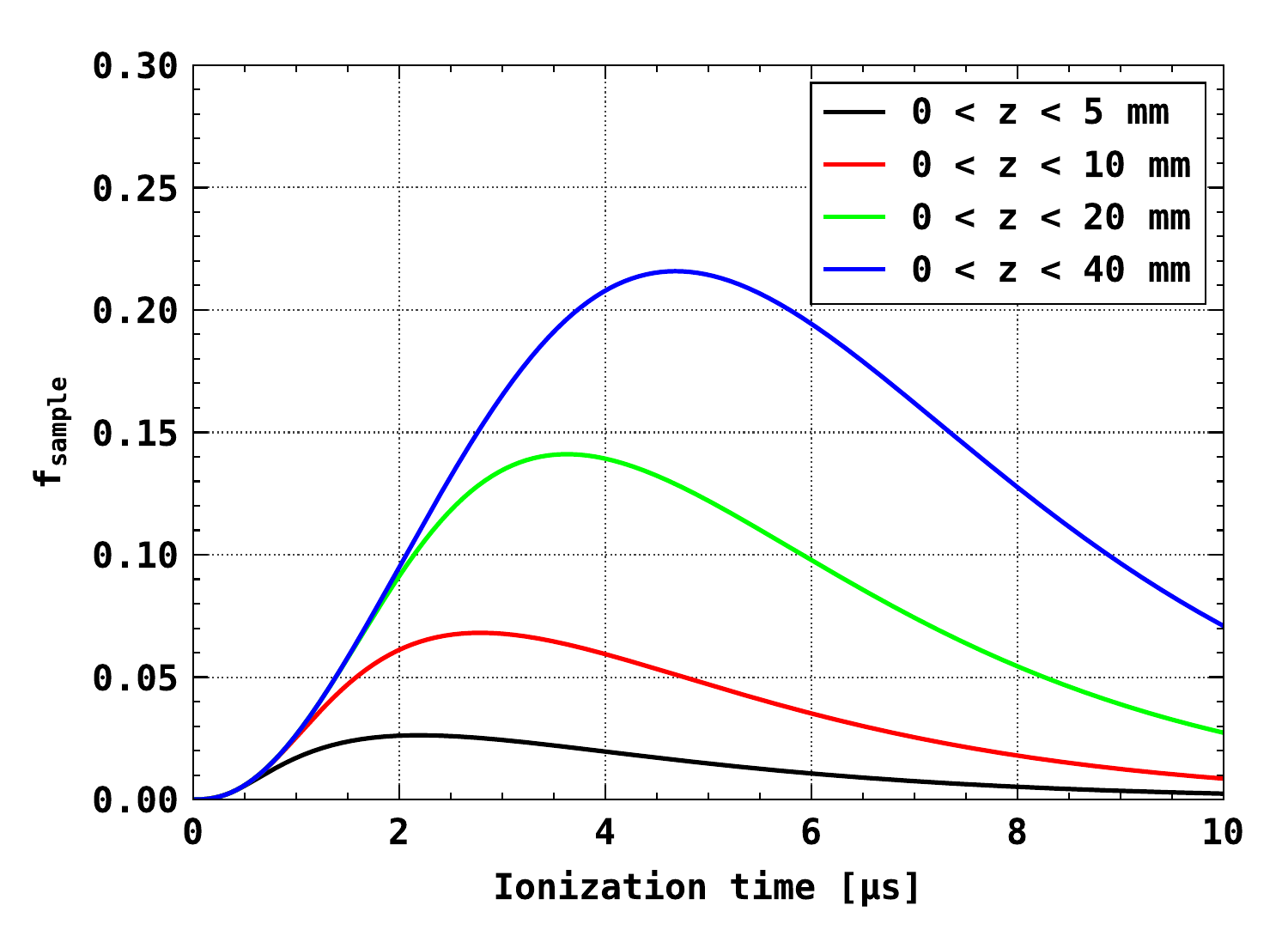}
  \caption{
  Left: Numerical calculation of the fraction of $\Mu$ atoms within the given $z$ range as a function of time. 
  Right: Numerical calculation of $f_{\rm sample}$ as a function of time.
  }
  \label{fig:f_sample_single_bunch}
\end{figure}

\reffiginit{fig:laser_eff}~(left) shows the fraction of $\Mu$ atoms within the laser-irradiation region divided by the total number of $\Mu$ atoms emitted into vacuum from the production target, and \reffig{fig:laser_eff}~(right) shows $f_{\rm sample}$ as functions of the laser-irradiation time and $z_1$, with the irradiation-region width fixed at $z_2-z_1=\qty{1}{\milli\meter}$.
\reffiginit{fig:f_sample_single_bunch} shows the results of the numerical calculation for different $z$ ranges.
The $\Mu$ fraction saturates relatively quickly as the irradiation region is extended in $z$.
In contrast, $f_{\rm sample}$ continues to increase for a wider irradiation region and approaches the ideal limit of \num{0.24}.
This difference arises because $\Mu$ atoms reaching larger distances have, on average, undergone conversion for a longer time and therefore receive a larger weight from the time-dependent conversion probability.

From the signal yield above, the single-event sensitivity to $\Pconv$ for a measurement time $T$ is
\begin{equation}
\mathcal{S}(T)
=
\frac{1}{
R_{\mu^{+}} T
\eta_{\Mu}
f_{\rm sample}
P_{\rm ion}
\epsilon_{\rm decay}
\epsilon_{\rm trans}
\epsilon_{\rm det}^{\mu^-}
\epsilon_{\rm det}^\text{X{\textendash}ray}
},
\end{equation}
where $\epsilon_{\rm det}^{\mu^-}$ and $\epsilon_{\rm det}^\text{X{\textendash}ray}$ are the efficiencies of muon detection and X-ray tagging, respectively.

\subsection{Signal detection}

Signal detection relies on the combination of the energy and timing information of the stopped $\mu^-$ and the characteristic muonic X-rays emitted after its capture by an atom.
Since the muon mass $m_\mu$ is approximately 206 times the electron mass $m_e$, the binding energies of muonic atoms, and thus the characteristic muonic X-ray energies, are typically a factor $m_\mu/m_e$ higher than corresponding ordinary electronic atoms, though the exact ratio depends on the atomic number and finite nuclear-size effects.

The muonic X-rays are emitted promptly after $\mu^-$ stops, typically within a picosecond, and their emission is approximately isotropic. 
Therefore, an extensive solid-angle coverage around the stopping detector is desirable to achieve a high detection efficiency.
In the energy region above $\mathcal{O}(100)$~\unit{\kilo\electronvolt}, the natural radioactive background is relatively low compared with that at lower energies, although contributions from environmental gamma rays, such as those from $^{40}$K, and the 511-\unit{\kilo\electronvolt} annihilation photons must be considered. In contrast, characteristic muonic X-rays can reach the MeV range for high-$Z$ elements.
Efficiently detecting such high-energy photons requires thick detector material, which increases detector volume, readout complexity, and cost.

Considering these requirements, scintillators containing elements that emit characteristic muonic X-rays with energies of $\mathcal{O}(100)$~\unit{\kilo\electronvolt} are promising candidates for the $\mu^-$ stopping detector.
The scintillator provides the arrival-time and energy-deposition information of the accelerated $\mu^-$, while surrounding semiconductor detectors, such as CdTe detector arrays~\cite{Takahashi2001, Katsuragawa2018}, detect characteristic muonic X-rays.
This configuration allows selection of the stopping material based on X-ray energies and detection efficiency, while providing extensive solid-angle coverage.
The choice of scintillator material, detector geometry, and X-ray energy range should be optimized by considering muon stopping efficiency, muonic X-ray emission probabilities, and background-rejection capability.

\begin{figure}
    \begin{minipage}[b]{0.49\columnwidth}
        \includegraphics[width=0.99\linewidth]{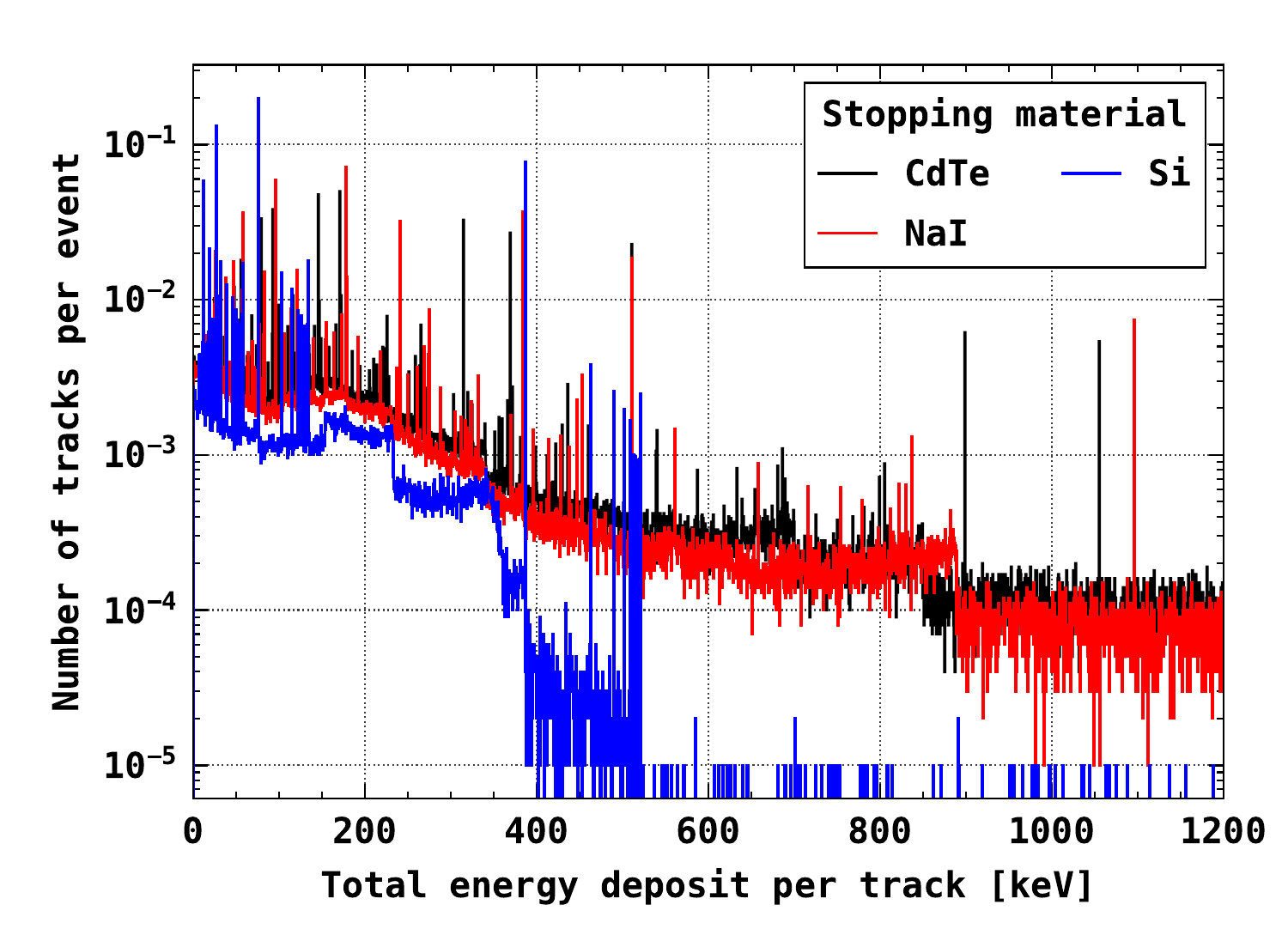}
    \end{minipage}
    \begin{minipage}[b]{0.49\columnwidth}
        \includegraphics[width=0.99\linewidth]{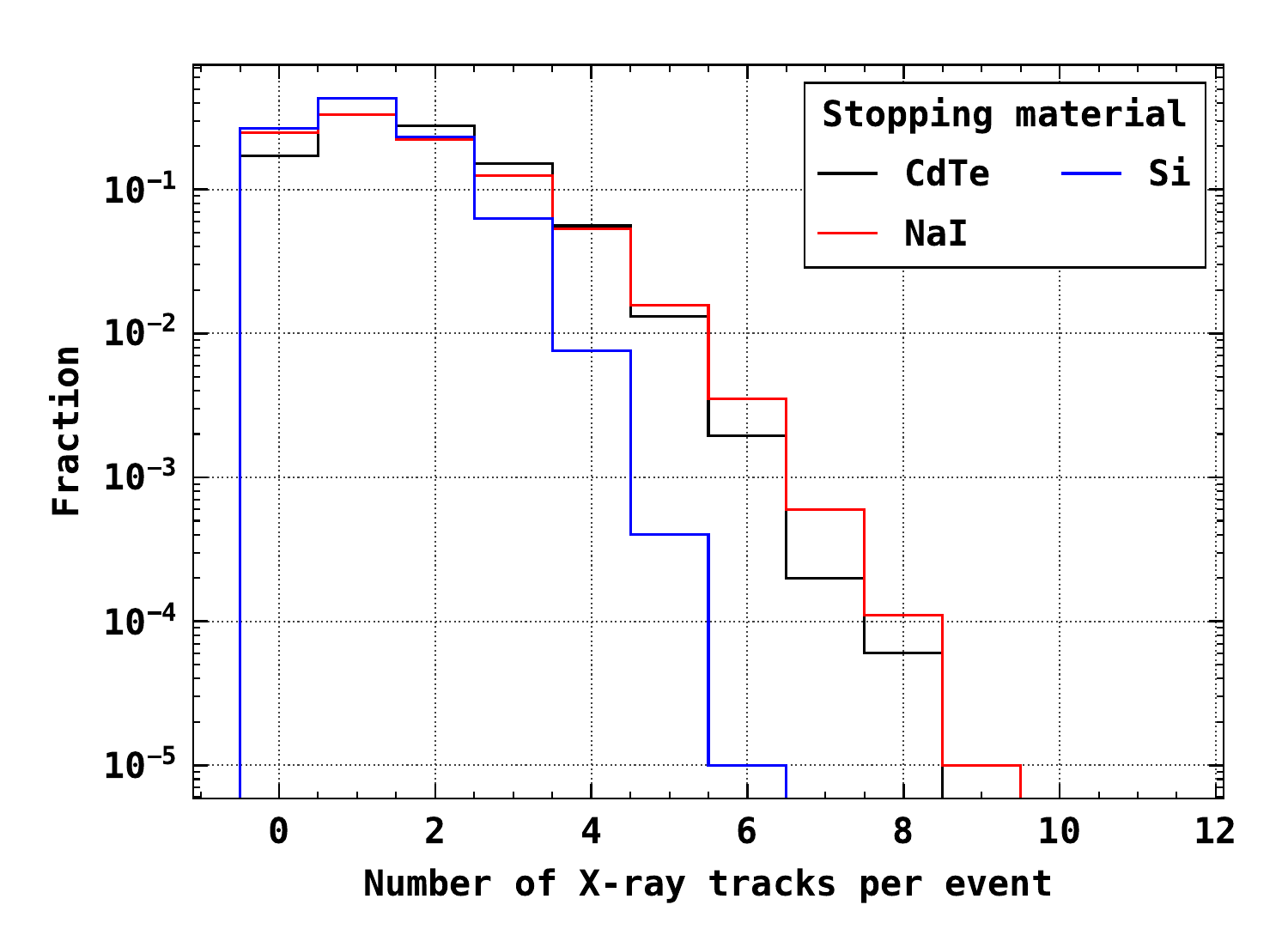}
    \end{minipage}
    \caption{Results of a detector simulation. Left: energy deposition in the CdTe X-ray detector within a \qty{1}{\nano\second} window around the arrival of $\mu^-$. 
    Right: number of tracks in the X-ray detector per single $\mu^-$ within the same time window.}
    \label{fig:xraysim}
\end{figure}

\reffiginit{fig:xraysim} compares the simulated energy deposition and X-ray hit multiplicity for different stopping materials, based on a \texttt{Geant4}-based Monte Carlo~\cite{collaboration2003geant4}.
Here we assume the X-ray detector as a hemispherical CdTe array as an example. 
These results provide a basis for optimizing the stopping detector and surrounding X-ray detectors.

\subsection{Background rejection principle\label{sec:setup:bg}}
A background event is one that produces a $\mu^-$-like hit in the $\mu^-$ detector and satisfies the signal properties (1)--(4) listed in \refsec{sec:setup:overview}.
It can arise in three ways: from a genuine $\mu^-$ originating from a source other than the conversion, from another particle mimicking the $\mu^-$, or from an accidental coincidence of unrelated hits in the $\mu^-$ and X-ray detectors.
\reftab{tab:bglist} lists the sources in each class together with the countermeasures.

\begin{table}[t]
    \caption{Potential background sources and countermeasures in the present scheme. 
    BM denotes the bending magnet, and ``X-ray'' the requirement of a coincident muonic X-ray.}
    \label{tab:bglist}
    \centering
    \begin{tabular}{lll}
        \hline
        Source & Particle & Countermeasures \\
        \hline
        \multicolumn{3}{l}{\textit{Genuine $\mu^-$ from other sources}} \\
        Standard-Model processes from the $\mu^+$ beam & $\mu^-$ & --- (not produced) \\
        Upstream beamline (contamination) & $\mu^-$ & Time gate \\
        Cosmic rays (stopping) & $\mu^-$ & Time gate, energy deposit \\
        \hline
        \multicolumn{3}{l}{\textit{Other particles mimicking the $\mu^-$}} \\
        Ionization of Mu, photoemission & $e^-$ & Accelerator, BM, X-ray \\
        Target and electrode surfaces & Negative ions & Accelerator, BM, X-ray \\
        Charge exchange at the target & Mu$^-$ & Time gate, X-ray \\
        Ionization of Mu, upstream beamline & $\mu^+$ & Extraction, BM, time gate, X-ray \\
        \hline
        \multicolumn{3}{l}{\textit{Accidental coincidences}} \\
        Beamline, muon decays ($\mu^-$ det.) & $e^\pm$, $\gamma$ & Time gate, energy deposit, X-ray \\
        Ionization lasers ($\mu^-$ det.) & Photons & Time gate, energy deposit, X-ray \\
        Cosmic rays ($\mu^-$ det.) & $\mu^\pm$, $p$, $\gamma$, etc. & Time gate, energy deposit, X-ray \\
        Beamline (X-ray det.) & $\mu^\pm$, $e^\pm$, $\gamma$ & Distance from the beamline, time gate \\
        Surroundings (X-ray det.) & $\gamma$, etc. & Shielding, time gate \\
        Cosmic rays (X-ray det.) & $\mu^\pm$, $p$, $\gamma$, etc. & Time gate, X-ray energy \\
    \hline
    \end{tabular}
\end{table}

\paragraph{Genuine $\mu^-$ from other sources}

In the present scheme, particles with the signal topology would require a $\mu^-$, which cannot be produced from the surface muon beam through any Standard Model process; these backgrounds are therefore absent by construction.
Genuine $\mu^-$ can reach the detector only as beam contamination or as cosmic rays.
The former, if present in the surface muon beam, arrive together with or earlier than the surface $\mu^+$, and are removed by the timing requirement.
Cosmic-ray $\mu^-$ stopping in the $\mu^-$ detector produce muonic X-rays as the signal does, but are suppressed by the narrow time gate and by the requirement on the energy deposit.

\paragraph{Other particles mimicking the $\mu^-$}

The extraction and acceleration select the charge and mass of the transported particles;
the electrostatic field extracts negatively charged particles toward the accelerator, and the RF accelerator then accepts only particles whose velocity at injection matches the design value and which stay in the accelerating phase up to the exit.
Electrons released in large numbers by the ionization of $\Mu$ are much faster than the $\mu^-$ due to the momentum conservation of the photoionization process, and those by photoemission from electrode surfaces hit by scattered light are also faster by at least a factor of $\sqrt{m_\mu/m_e}$.
Negative ions from the target and electrode surfaces, such as \ce{H-} and \ce{O-}, are slower by a factor of three or more.
They all lie far outside the velocity acceptance.
Negative muonium ions, $\Mu^- = (\mu^+e^-e^-)$, have almost the same mass as the $\mu^-$ and can pass the accelerator~\cite{Bae:2018atj}, but are formed promptly at the arrival of the surface muon beam and swept out of the extraction region long before $t_\mathrm{L}$, so that they are rejected by the timing requirement.
Furthermore, none of these species produces muonic X-rays.

\paragraph{Accidental coincidences}

Hits in the $\mu^-$ detector from beam-related radiation, scattered light from the ionization lasers, decays of nearby muons, and cosmic rays can coincide accidentally with an X-ray-like signal in the X-ray detector.
Such coincidences are suppressed by requiring the arrival of $\mu^-$ within a narrow window, typically \qty{1}{\nano\second}, defined by $t_\mathrm{L}$, the time of flight, and the RF phase, with an energy deposit consistent with $T_\mathrm{f}$, and by requiring a coincident X-ray at the characteristic energy of the stopping material.
Since the muonic X-rays are emitted within about a picosecond after the $\mu^-$ stops, the coincidence window is limited only by the detector time resolution.
The acceleration itself supports this rejection in two ways.
First, the kinetic energy $T_\mathrm{f}$ allows the arrival time and energy deposit of the $\mu^-$ to be measured simultaneously and precisely, which is hard for thermal muons.
Second, the small beam spot and the time of flight allow a compact, well-shielded detector system to be placed far from the target and the upstream beamline.

In summary, genuine $\mu^-$ from other sources are rejected by timing, supplemented, for cosmic rays, by the energy-deposit requirement, whereas a background in the other two classes must pass several requirements simultaneously.
Since these requirements are imposed by different parts of the apparatus, their rejection factors largely multiply.
A technical and notable feature from an experimental point of view is that most of the background sources can be measured in situ under exactly the same experimental configuration with the light-source frequency detuned. 
Such measurement would allow the experiment to precisely calibrate the background evaluation, which is particularly important when a signal candidate is observed.

\section{Benchmark sensitivity with the J-PARC H2 design parameters\label{sec:ses}}

The discussion so far does not depend on a particular facility.
To give a concrete scale to the sensitivity, we evaluate it with one realistic set of parameters, namely those of the H2 area of the J-PARC MLF, where a high-intensity pulsed surface muon beamline, a $\Mu$ production target, high-power light sources, and a linear accelerator have been developed or are under construction~\cite{Yamazaki:2026Hline}.
As a benchmark configuration, we assume that the radio-frequency quadrupole (RFQ), the first stage of the linear accelerator, is used as an active particle-selection element for the signal $\mu^-$. 

\subsection{Setup\label{sec:ses:setup}}
The H-line of the MLF delivers a pulsed surface muon beam to the H2 area at a repetition rate of \qty{25}{\hertz}, with an intensity of \qty{1e8}{\muplus\per\second} and a momentum spread of 5\%~\cite{Kawamura:2018apy}.
The muon beam has a double-bunch structure, with the two bunches separated by approximately \qty{600}{\nano\second}.
According to a previous study~\cite{ZHANG2022167443}, approximately 1\% of the incident surface muons are emitted into vacuum as $\Mu$ from a silica aerogel target.

After a certain delay ($t=t_\mathrm{L}$), a \qty{122}{\nano\meter} laser pulse is fired for the $1S$--$2P$ excitation of $\Mu$ and $\aMu$.
Simultaneously, a \qty{355}{\nano\meter} laser pulse ionizes the excited atoms, producing thermal $\mu^-$.
The laser irradiation region is taken to be $1<z<6$~\unit{\milli\meter} and $|y|<25$~\unit{\milli\meter}, with the laser propagating along the $x$ axis~\cite{10.1093/ptep/ptz030}.
The ionization efficiency within this region is calculated to be 0.73~\cite{10.1093/ptep/ptz030}.
Three-axis coils installed around the Mu production target allow the magnetic field in the conversion region to be controlled. 
For the benchmark configuration, the magnetic field in the conversion region is assumed to be zero.
The maximum magnetic field applicable there is limited by the fact that charged particles produced in a magnetic field acquire additional transverse momentum when extracted into a zero-field region, owing to the conservation of canonical angular momentum~\cite{10.1063/1.1145443}. 
It is $\mathcal{O}(0.01)$~\unit{\tesla} considering the phase-space acceptance of the RFQ for the muon linac at J-PARC.

An electrostatic lens system, known as the Soa lens~\cite{soalens}, extracts the $\mu^-$ with an energy of \qty{5.6}{\kilo\electronvolt} and focuses them into the subsequent RFQ, with the polarity of the voltage applied to each electrode reversed from that used for $\mu^+$ transport.
The RFQ is operated at \qty{324}{\mega\hertz} and accelerates the $\mu^-$ to \qty{0.34}{\mega\electronvolt}~\cite{10.1093/ptep/ptac067}.

The \qty{0.34}{\mega\electronvolt} muons emerging from the RFQ form a microbunched beam with a bunch spacing of approximately \qty{3.1}{\nano\second}. 
The expected rms duration of each microbunch is about \qty{60}{\pico\second}. 
At the muon detector, the beam is expected to have a transverse size of a few millimeters.
These beam parameters can be readily measured and validated using an accelerated $\mu^+$ beam under equivalent operating conditions. 
The RFQ has a transverse acceptance of approximately \qty{10}{\pi~\mmmrad} for the signal muons. 
Electrons produced in rare muon decays or other rare processes could mimic the signal if they happen to have a momentum comparable to that of the 0.34 MeV muons; however, the effective acceptance for such electrons is estimated by a simulation to be below \qty{1e-7}{\pi~\mmmrad}, making it negligible.

The RFQ is followed by a transport section consisting of a quadrupole doublet and a bending magnet.
In this benchmark, we assume that a NaI scintillator is used to stop and detect the accelerated $\mu^-$, and that the subsequent muonic X-rays are detected by a surrounding CdTe array.
The detector complex would sit at least \qty{3}{\meter} downstream from the $\Mu$ target.
It would be possible to locate it farther away, as the decay length of the accelerated $\mu^-$ is $\beta\gamma c\tauMu=\qty{53}{\meter}$.

\subsection{Single-event sensitivity\label{sec:ses:yield}}

\reftab{tab:eff} lists the efficiency of each process for an experiment in the H2 area.
Values supported by measurements or simulations are indicated where available; the others are assumptions or results of the calculation in this work.

\begin{figure}[t]
    \centering
    \includegraphics[width=0.65\linewidth]{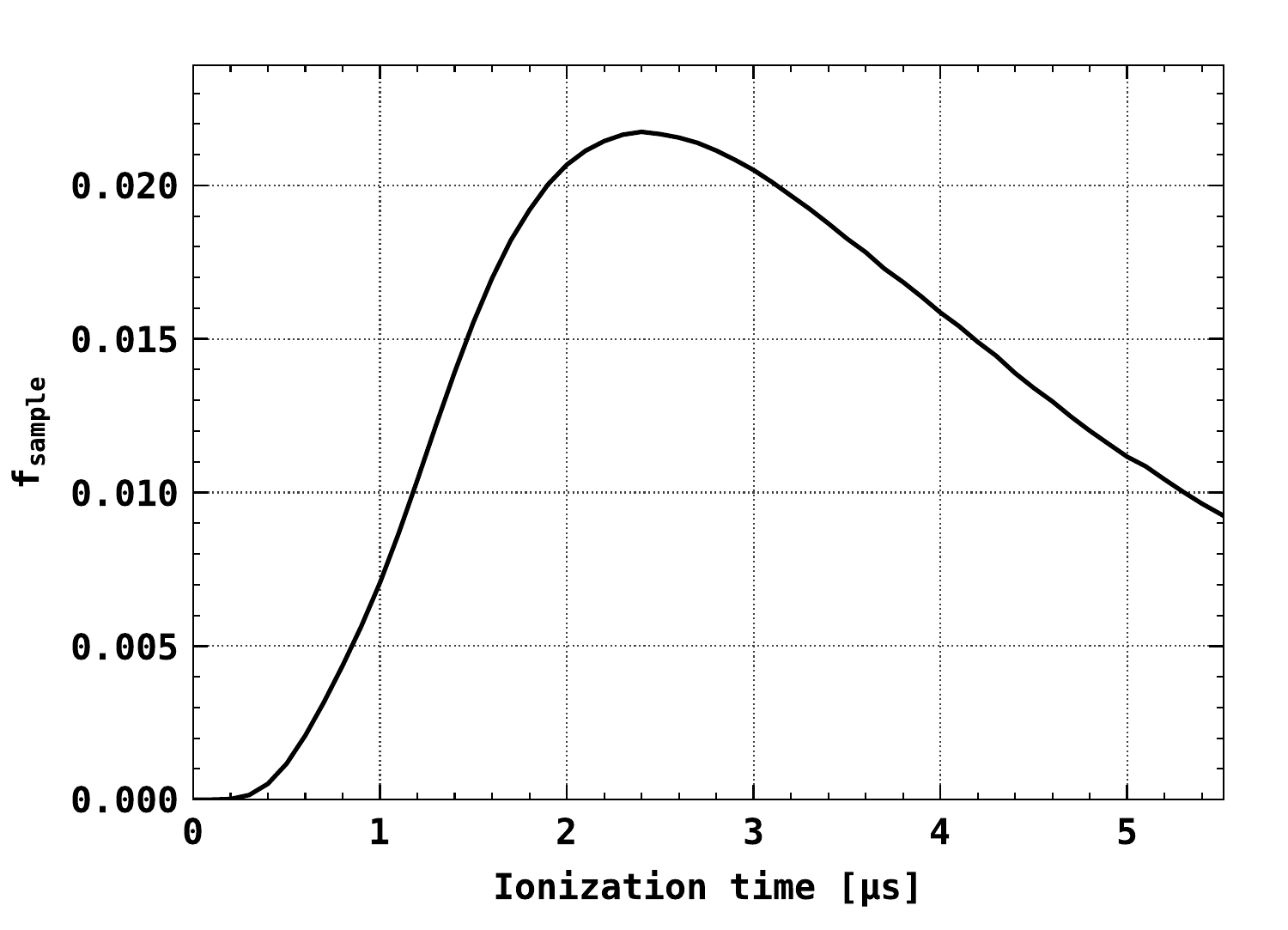}
    \caption{
    Numerical simulation result for $f_{\mathrm{sample}}$.
    The laser irradiation region is taken to be $1<z_\mathrm{laser}<6$~mm and $|y|<25$~mm, with the laser propagating along the $x$ axis.
    The value of $f_{\mathrm{sample}}$ reaches \num{0.022} at the optimal ionization time.
    }
    \label{fig:f_sample_h2}
\end{figure}

Unlike the one-dimensional treatment in Sec.~\ref{sec:setup:conv}, the finite laser width in the $y$ direction causes transverse losses of Mu atoms. 
We therefore evaluate $f_{\mathrm{sample}}$ numerically using a simulation sample developed for the J-PARC muon $g-2$/EDM experiment, which provides the emission position, velocity, and time of each Mu atom and includes the surface-muon stopping distribution in the aerogel target.
Figure~\ref{fig:f_sample_h2} shows the result of the numerical simulation. 
From the simulation, the optimal laser irradiation time for maximizing $f_{\rm sample}$ is determined to be $t_{\mathrm{L}}=2.4$~\unit{\micro\second} after the arrival of the first surface-muon bunch. 
The corresponding value of $f_{\rm sample}$ is calculated to be \num{0.022}.

The calculation above assumes the laser irradiation region of the nominal H2 design. 
Beyond this configuration, $f_{\rm sample}$ can be increased to 0.036 by choosing the laser irradiation region to be $9<z<14$~\unit{\milli\meter}.
A wider irradiation region would provide further improvement, although the available laser pulse energy and beam transport must be considered in the final optimization.
The efficiencies of $\epsilon_{\rm det}^{\mu^-}=1$ and $\epsilon_{\rm det}^\text{X{\textendash}ray}=0.25$ are assumptions that depend on the choice of both the $\mu^-$ and X-ray detectors.

\begin{figure}[t]
    \centering
    \includegraphics[width=0.75\linewidth]{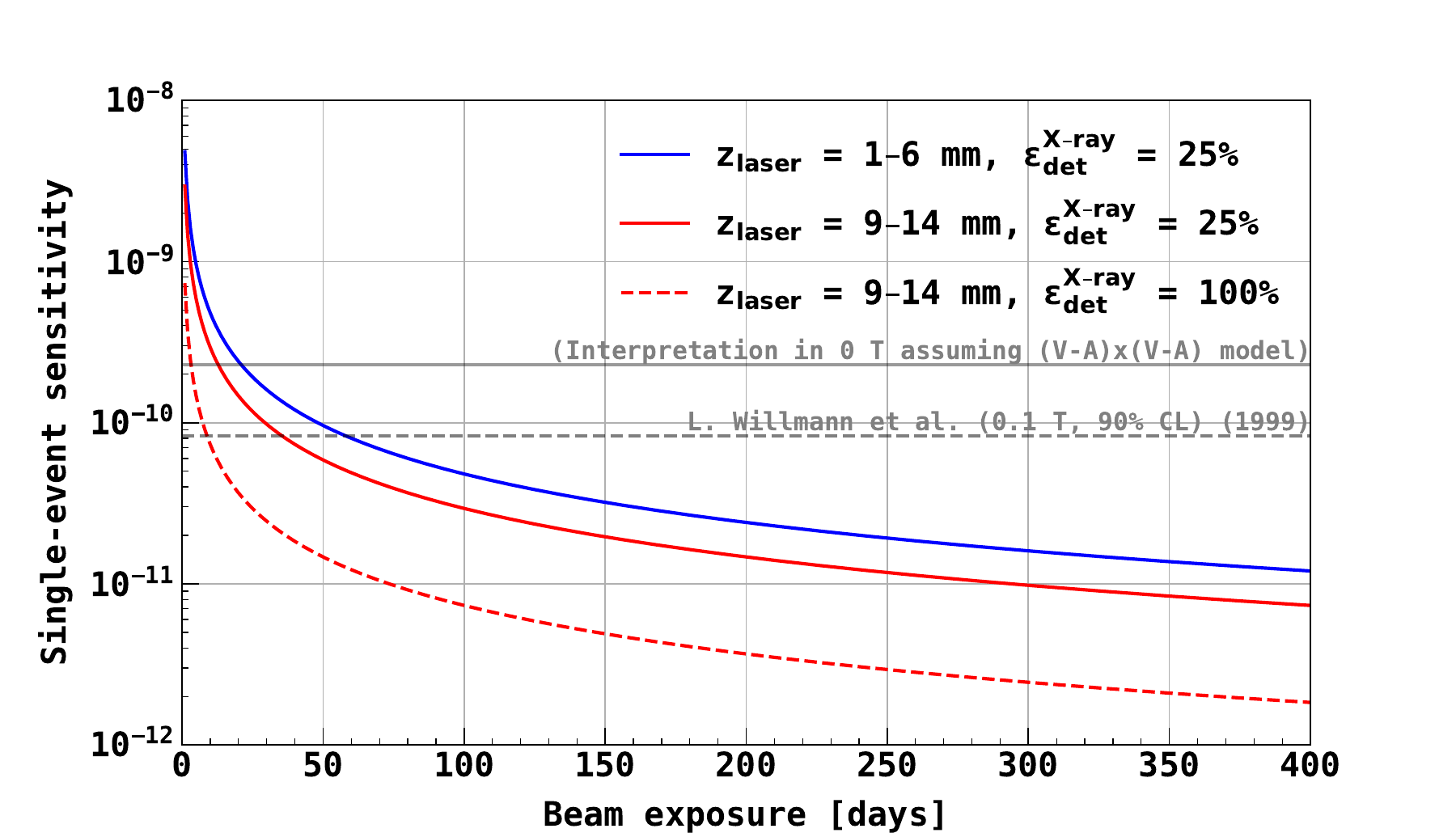}
    \caption{Single-event sensitivity as a function of beam exposure in the benchmark configuration.
    Three scenarios are shown: the laser irradiation region at a position compatible with the H2 setup~(blue) and at the optimal position~(red), both with $\epsilon_{\rm det}^\text{X{\textendash}ray}$ of \num{0.25}, and the latter with $\epsilon_{\rm det}^\text{X{\textendash}ray}$ of unity~(dashed).
    Also shown are the current best limit at \qty{0.1}{\tesla}~(gray dashed) and its zero-field equivalent assuming the ${(V-A)\times(V-A)}$ model~(gray solid) at 90\% CL~\cite{Willmann:1998gd}.
    Note that the 90\% CL upper limit corresponds to \num{2.3} times the single-event sensitivity assuming no background events.
    }
    \label{fig:ses}
\end{figure}

\reffiginit{fig:ses} shows the single-event sensitivity as a function of the beam exposure for different scenarios.
Note that the current limit shown in the figure is a 90\% CL upper limit; with no background and no observed events, a 90\% CL upper limit corresponds to \num{2.3} times the single-event sensitivity.
With the optimal laser irradiation region, the expected 90\% CL upper limit reaches the zero-field equivalent of the current best limit~\cite{Willmann:1998gd} for the ${(V-A)\times(V-A)}$ interaction after approximately \qty{30}{days} of beam
exposure.
The single-event sensitivity reaches \num{1e-11} after \qty{300}{days}, which scales inversely with $\epsilon_{\rm det}^\text{X{\textendash}ray}$.

\begin{table}[t]
    \centering
    \caption{Breakdown of the parameters entering the signal yield for the benchmark setup in the H2 area.
    For $f_{\mathrm{sample}}$, two values are given for different positions of the ionization laser, $z_\mathrm{laser}$: one compatible with the nominal design of the H2 instruments, and one for an optimal laser position.
    Some of the other parameters are taken from the simulation of the muon $g-2$/EDM experiment~\cite{10.1093/ptep/ptz030}.}
    \begin{tabular}{cccc} \hline
        Parameter & Value & Note & Ref.\\ \hline
        $R_{\mu^{+}}$ & \qty{1e8}{\muplus\per\second} &  & \cite{Kawamura:2018apy} \\ \hline
        $\eta_{\Mu}$ & \num{0.01} &  & \cite{ZHANG2022167443} \\ 
        $f_{\mathrm{sample}}$ & \num{0.022} (\num{0.036}) & Numerical simulation & See text \\
        $P_{\rm ion}$  & 0.73 & Simulation & \cite{10.1093/ptep/ptz030} \\
        $\epsilon_{\rm decay}$ & \num{0.6} & Simulation & \cite{10.1093/ptep/ptz030} \\
        $\epsilon_{\rm trans}$ & \num{1} & Simulation & \cite{10.1093/ptep/ptz030} \\
        $\epsilon_{\rm det}^{\mu^-}$ & \num{1} & Assumption & \\
        $\epsilon_{\rm det}^\text{X{\textendash}ray}$ & \num{0.25} & Assumption \\ \hline 
        \begin{tabular}{c} Signal rate \\ (per unit $\Pconv$) \end{tabular} & \num{2.4e3} (\num{3.9e3})~\unit{\per\second} & & \\ \hline
    \end{tabular}
    \label{tab:eff}
\end{table}

\section{Discussion and outlook\label{sec:discuss}}
In this work, we propose a novel scheme to search for $\Mu$-to-$\aMu$ conversion based on active photoionization of the converted $\aMu$ and acceleration of the resulting $\mu^-$.  
A linear accelerator is used not only to raise the $\mu^-$ energy to a detectable level but also to reject background particles.
Tagging of the muonic X-rays from the $\mu^-$ stopped in the detector provides further confirmation of the signal.
The magnetic field in the conversion region also serves as an experimental control parameter, allowing magnetic-field scans of the conversion probability.

Two issues remain to be addressed toward its realization.
First, the background spectrum in both time and energy domains in the actual experimental environment must be measured.
Although far fewer beam-induced particles are generally expected farther away from the primary beamline, the properties of the backgrounds depend strongly on the exact site of the experiment.
Second, the design of the $\mu^-$ and X-ray detector system must be optimized.

The present scheme is complementary to the coincidence-based experiments such as MACS and MACE particularly if a conversion signal is observed.
Owing to the different background characteristics, a signal in one approach can be tested independently by the other.
Moreover, measurements under different magnetic-field conditions, \qty{0.1}{\tesla} in the coincidence experiments and lower in the present scheme, together constrain the underlying interaction structure.

\section*{Acknowledgment}
The authors thank Tsutomu Mibe, Junji Tojo, Shohei Shirabe, Yuichi Uesaka, and
Takeshi Fukuyama for discussions on the proposed experimental scheme and on the
preparation of this manuscript.
They also thank the J-PARC muon $g-2$/EDM collaboration for permission to use
the muonium simulation sample developed for its experiment.
The authors used large language models, Claude Opus 5.5 (Anthropic) and
GPT-6 Astra Pro (OpenAI), for writing code and for drafting and proofreading
the English text; all output was reviewed and verified by the authors.
This work was supported in part by JSPS KAKENHI Grant Number JP23K22508.


\bibliographystyle{ptephy}
\bibliography{bib}


\appendix

\section{Signal yield in the laser-ionization method\label{sec:app:sigcalc}}
In this appendix, we derive a model to numerically evaluate $f_{\rm sample}$, which quantifies the fraction of the ideal time-integrated conversion yield sampled at a given laser irradiation time and within a given interaction region. 
The model accounts for $\Mu$ emission from the production target, subsequent ballistic propagation in vacuum, and the time dependence of the $\Mu$-to-$\aMu$ conversion.

\subsection{Modeling}
We first introduce several assumptions.
The primary muon beam is assumed to be a pulsed beam consisting of a single bunch with a bunch width sufficiently shorter than the $\Mu$ emission timescale of the order of a microsecond. Extension of the model to multiple bunches, such as the J-PARC two-bunch structure, is straightforward.

Mu is assumed to be produced inside the material at $t=0$, and the time at which it reaches the surface and is emitted into vacuum is denoted by $t_{\mathrm e}$.

Let the initial stopping-depth distribution be described by a normalized probability density $\rho(x)$.
If $f_{\mathrm{FP}}(t_{\mathrm e}\mid x)$ denotes the probability density for a Mu atom initially at depth $x$ to reach the surface for the first time at $t_{\mathrm e}$, the emission-time distribution neglecting Mu decay is
\begin{equation}
  F_0(t_{\mathrm e})
  =
  \int_0^\infty
  \rho(x)\,
  f_{\mathrm{FP}}(t_{\mathrm e}\mid x)\,
  \dd x .
\end{equation}

For one-dimensional diffusion in a semi-infinite medium with diffusion coefficient $D$ and an absorbing boundary at $x=0$,
\begin{equation}
  f_{\mathrm{FP}}(t_{\mathrm e}\mid x)
  =
  \frac{x}{\sqrt{4\pi D t_{\mathrm e}^{3}}}
  \exp\left(
    -\frac{x^2}{4Dt_{\mathrm e}}
  \right),
  \qquad t_{\mathrm e}>0 .
\end{equation}

For a uniform stopping distribution, \(\rho(x)=1/L\) for \(0<x<L\), and the emission-time distribution becomes
\begin{equation}
  F_0(t_{\mathrm e})
  =
  \frac{1}{L}
  \sqrt{\frac{D}{\pi t_{\mathrm e}}}
  \left[
    1-\exp\left(
      -\frac{L^2}{4Dt_{\mathrm e}}
    \right)
  \right].
\end{equation}

Including decay before emission, the probability for an initially produced Mu atom to be emitted into vacuum is
\begin{equation}
  \eta_{\mathrm{emit}}
  =
  \int_0^\infty
  F_0(t_{\mathrm e})
  \exp\left(-\frac{t_{\mathrm e}}{\tauMu}\right)
  \dd t_{\mathrm e}.
\end{equation}

If the initial number of Mu atoms is $N_{\Mu,0}$, the total number of Mu atoms emitted into vacuum is
\begin{equation}
  N_{\mathrm{emit}}
  =
  N_{\Mu,0}\,\eta_{\mathrm{emit}} .
\end{equation}

During a time interval $u$ after emission, a Mu atom travels a distance $z=v_z u$.
The spatial-distribution density at time $u$ after emission can therefore be written in terms of the probability density $g(v_z)$ of the velocity component normal to the surface as
\begin{align}
  K(z,u)
  &=
  \int_0^\infty
  g(v_z)\,
  \delta(z-v_z u)\,
  \dd v_z
  \\
  &=
  \frac{1}{u}
  g\left(\frac{z}{u}\right),
  \qquad z>0,\quad u>0 .
\end{align}
The explicit form of $g(v_z)$ is given below.

Including decay during propagation, the Mu density at time $t$ and position $z$, normalized to the total number of emitted Mu atoms, is
\begin{equation}
  \frac{1}{N_{\mathrm{emit}}}
  \frac{\dd N_{\Mu}}{\dd z}(z,t)
  =
  \frac{e^{-t/\tauMu}}{\eta_{\mathrm{emit}}}
  \int_0^t
  F_0(t_{\mathrm e})\,
  K(z,t-t_{\mathrm e})\,
  \dd t_{\mathrm e}.
\end{equation}
Using the conversion probability given in Eq.~(\ref{eq:conversion_time}), and noting that the conversion starts after emission at \(t_\mathrm{e}\), the corresponding $\aMu$ density is
\begin{equation}
  \frac{1}{N_{\mathrm{emit}}}
  \frac{\dd N_{\aMu}}{\dd z}(z,t)
  =
  \Pconv\,
  \frac{e^{-t/\tauMu}}{\eta_{\mathrm{emit}}}
  \int_0^t
  F_0(t_{\mathrm e})\,
  K(z,t-t_{\mathrm e})\,
  \frac{1}{2}
  \left(
    \frac{t-t_{\mathrm e}}{\tauMu}
  \right)^2
  \dd t_{\mathrm e}.
\end{equation}

Suppose that the laser uniformly covers the region $z_1<z<z_2$ and is applied instantaneously at time $t$.
The number of $\aMu$ atoms present within the laser interaction region is then
\begin{equation}
\begin{split}
  N_{\aMu}^{\mathrm{laser}}(t)
  &=
  \int_{z_1}^{z_2}
  \frac{\dd N_{\aMu}}{\dd z}(z,t)\,
  \dd z
  \\
  &=
  \Pconv\,N_{\mathrm{emit}}\,
  f_{\mathrm{sample}} .
\end{split}
\end{equation}

Here, $\Pconv N_{\mathrm{emit}}$ corresponds to the ideal time-integrated conversion yield before detector acceptance and efficiency.
The remaining factor is
\begin{equation}
  f_{\mathrm{sample}}
  \equiv
  \frac{e^{-t/\tauMu}}{\eta_{\mathrm{emit}}}
  \int_{z_1}^{z_2}
  \int_0^t
  F_0(t_{\mathrm e})\,
  K(z,t-t_{\mathrm e})\,
  \frac{1}{2}
  \left(
    \frac{t-t_{\mathrm e}}{\tauMu}
  \right)^2
  \dd t_{\mathrm e}
  \dd z .
\end{equation}
Thus, $f_{\rm sample}$ represents the fraction of the ideal time-integrated conversion yield sampled within the laser interaction region at a given laser irradiation time.

Finally, we derive the explicit form of \(g(v_z)\).
For Mu atoms emitted into vacuum, let $v$ be the speed, $\theta$ the angle relative to the surface normal, and $\xi=\cos\theta$.
The normalized speed and angular distributions are denoted by $p_v(v)$ and $p_\xi(\xi)$, respectively.

For cosine-law emission,
\begin{equation}
  p_\xi(\xi)=2\xi,
  \qquad 0<\xi<1.
\end{equation}

Since the velocity component normal to the surface is $v_z=v\xi$, its probability density is
\begin{equation}
  g(v_z)
  =
  \int_0^\infty \dd v
  \int_0^1 \dd\xi\,
  p_v(v)\,p_\xi(\xi)\,
  \delta(v_z-v\xi).
\end{equation}

For the speed distribution of the emitted Mu atoms, we use the Maxwell–Boltzmann distribution at a temperature of $T$,
\begin{equation}
  p_v(v)
  =
  \frac{4}{\sqrt{\pi}}a^{3/2}v^2e^{-av^2},
  \qquad
  a=\frac{m_{\Mu}}{2k_{\mathrm B}T}.
\end{equation}
The distribution of the normal velocity component is then
\begin{equation}
  g(v_z)
  =
  4a v_z\,
  \operatorname{erfc}\!\left(\sqrt{a}\,v_z\right),
  \qquad v_z>0 .
\end{equation}

These expressions can be used to numerically evaluate the signal yield and sensitivity of the present method.

\subsection{Limit of a sufficiently large laser-irradiation region}

As a simple limiting case, we consider a laser-irradiation region that is sufficiently large compared with the spatial extent of the Mu distribution, such that the interaction region can effectively be taken as $0<z<\infty$.
In this limit, the spatial integration can be performed analytically.
If, in addition, the width $L$ of the initial Mu distribution is sufficiently larger than the characteristic emission-depth scale $\sqrt{D\tauMu}$,
\begin{equation}
  F_0(t_{\mathrm e})
  \simeq
  \frac{1}{L}
  \sqrt{\frac{D}{\pi t_{\mathrm e}}}.
\end{equation}
Under these conditions,
\begin{equation}
  f_{\mathrm{sample}}(t)
  =
  \frac{8}{15\sqrt{\pi}}
  \left(
    \frac{t}{\tauMu}
  \right)^{5/2}
  e^{-t/\tauMu}.
\end{equation}

The sampling factor $f_{\mathrm{sample}}(t)$ reaches its maximum at
\begin{equation}
  t=\frac{5}{2}\tauMu ,
\end{equation}
with
\begin{equation}
  f_{\mathrm{sample}}^{\mathrm{max}}
  =
  \frac{8}{15\sqrt{\pi}}
  \left(\frac{5}{2}\right)^{5/2}
  e^{-5/2}
  \simeq 0.244 .
\end{equation}
Thus, even for an infinitely large interaction region, the maximum sampling factor is 0.244.

\end{document}